\documentclass[journal,10pt]{IEEEtran}
\usepackage[T1]{fontenc}
\usepackage[utf8]{inputenc}
\usepackage{amsmath,amssymb,amsthm}
\usepackage{graphicx}
\usepackage{cite}
\usepackage{xcolor}
\newtheorem{theorem}{Theorem}
\newcommand{\E}{\mathbb{E}}
\begin{document}
\title{Joint TDoA/RSS Localization With Multiple RISs Under Gain Uncertainty}
\author{Parham Moshashaei$^{*}$, Seyed Amirmahdi Sadrzadeh$^{*}$, Rouhollah Amiri, Mohammad Mahdi Mojahedian
\thanks{$^{*}$Equal contribution.}
\thanks{The authors are with the Department of Electrical Engineering, Sharif University of Technology, Tehran, Iran (e-mail: \{parham.moshashaei23, mahdi.sadr01, amiri, mojahedian\}@sharif.edu).}}
\markboth{}{}
\maketitle

\begin{abstract}

Received signal strength (RSS) can complement timing measurements when limited bandwidth reduces delay-estimation accuracy. In reconfigurable intelligent surface (RIS)-assisted localization, however, uncertainty in the effective RIS gains degrades the distance information carried by RSS. We consider asynchronous three-dimensional localization in a single-antenna link with a direct reference path and multiple RIS-assisted paths. Time differences of arrival (TDoA) and received-power ratios eliminate the common clock offset and transmit-power scale, respectively. We derive algebraic equations relating TDoA and RSS measurements to the user position and develop a weighted least-squares (WLS) estimator subject to geometric consistency constraints. The estimator uses a first-order residual covariance that accounts for correlations due to joint path extraction and a common reference path, as well as RIS gain uncertainty. We derive a hybrid Cram\'er–Rao bound (HCRB) directly from the received signal model, retaining all cross-path information. We also establish sufficient conditions for semidefinite relaxation to recover the global optimum of the fixed-weight WLS problem under small perturbations. Monte Carlo simulations at the channel-parameter level show that joint TDoA and RSS processing can improve localization accuracy at limited bandwidth when the RIS gains are sufficiently well calibrated.
\end{abstract}

\begin{IEEEkeywords}
Reconfigurable intelligent surfaces (RIS), asynchronous radio localization, time difference of arrival (TDoA), received signal strength (RSS), RIS gain uncertainty, weighted least squares (WLS), hybrid Cram\'er--Rao bound (HCRB).

\end{IEEEkeywords}

\section{Introduction}

Reconfigurable intelligent surfaces (RISs) can enhance radio localization by introducing controllable propagation paths in addition to those naturally available in the environment~\cite{wymeersch2020radio,ma2023survey}. The localization capabilities of RIS-assisted systems have been investigated through position and orientation error bounds for both synchronous and asynchronous signaling~\cite{elzanaty2021ris}. Joint three-dimensional localization and synchronization with single-antenna transceivers have been demonstrated using delay and angular information obtained through multiple RIS phase profiles~\cite{keykhosravi2021siso}. Such approaches have also been extended to near-field multipath environments~\cite{yan2025ris}, while Bayesian information analysis has characterized the effects of RIS configurations and nuisance parameters on far-field localization~\cite{emenonye2024farfield}.

In asynchronous systems, time differences of arrival (TDoAs) between the direct and RIS-assisted paths provide geometric information without requiring knowledge of the common clock offset. However, limited signal bandwidth makes closely spaced paths difficult to distinguish, thereby reducing delay-estimation accuracy. Received signal strength (RSS) can provide complementary distance information under such conditions. Joint timing and RSS localization has been extensively studied in conventional multi-anchor networks. Semidefinite programming has been employed to combine time-of-arrival (ToA) and RSS measurements~\cite{laaraiedh2011sdp} and mitigate non-line-of-sight (NLoS) measurement biases~\cite{katwe2020nlos}. In asynchronous networks, hybrid ToA/RSS localization has been developed with self-calibration of propagation parameters and clock offsets~\cite{coluccia2019hybrid}. An algebraic weighted least-squares (WLS) estimator combining TDoA and differential RSS has been developed for source localization under unknown transmit power~\cite{wang2020tdoarssd}. Uncertainties in the path-loss exponent and anchor positions have been addressed through robust differential RSS localization~\cite{yang2018robust}, while a factor graph-based approach has been developed to jointly estimate the source position, transmit power, and path-loss exponent using RSS and TDoA~\cite{wang2025factorgraph}.

In RIS-assisted localization, the distance information conveyed by RSS depends not only on propagation loss but also on the effective reflection gains of the RISs. Hardware-aware RIS beam design based on experimentally characterized reflection coefficients has been investigated in~\cite{rahal2023performance}, while the impact of transceiver impairments on multi-RIS localization has been analyzed in~\cite{ghaseminajm2022ris}. Joint localization and hardware calibration methods have been developed to account for phase-dependent amplitude variations~\cite{ozturk2023amplitude} and diagnose RIS element failures~\cite{ozturk2024pixel}. Hardware impairments and mutual coupling have also been considered in joint channel estimation and localization using dictionary learning~\cite{bayraktar2024joint}. More recently, reduced-dimensional amplitude models have been proposed to reduce the estimation burden associated with detailed RIS response models~\cite{sun2026near}.

Motivated by these developments, we investigate joint TDoA/RSS localization in an asynchronous single-input single-output (SISO) system comprising a single base station (BS) and multiple RISs operating with fixed configurations. The direct and RIS-assisted paths provide complementary timing and power information for three-dimensional user localization. Effective fusion of these measurements requires accounting for both residual uncertainty in the calibrated RIS gains and correlated errors arising from joint extraction of the multipath channel parameters and the use of a common reference path. To this end, we develop a covariance-aware localization framework that incorporates these uncertainties into the position estimator and its theoretical performance bound. The main contributions of this paper are summarized as follows:

\begin{itemize}

\item \textit{Joint TDoA/RSS localization formulation:} We derive algebraic position constraints for asynchronous three-dimensional localization with multiple RISs using delay differences and normalized received-power ratios. The formulation eliminates the unknown clock offset and transmit-power scale while incorporating residual RIS gain uncertainty.

\item \textit{Covariance-aware position estimation:} We derive a first-order residual covariance that accounts for cross-path extraction correlations, correlations induced by the common reference path, and residual RIS gain uncertainty. Based on this covariance, we develop a geometrically constrained, iteratively reweighted WLS estimator.

\item \textit{Performance bounds and theoretical analysis:} We derive a waveform-based hybrid Cram\'er--Rao bound (HCRB) that incorporates the statistical uncertainty of RIS gains and retains the full cross-path information. We also establish sufficient conditions for the exactness of a fixed-weight semidefinite relaxation (SDR) under small perturbations.

\item \textit{Performance evaluation:} Through post-extraction Monte Carlo simulations, we investigate the effects of bandwidth, signal-to-noise ratio (SNR), and RIS gain uncertainty on localization accuracy and identify the operating regimes in which joint TDoA/RSS processing improves localization performance.

\end{itemize}

The remainder of this paper is organized as follows. Section~\ref{sec:system_model} introduces the system model. Section~\ref{sec:fundamental_limits} derives the theoretical performance bounds, and Section~\ref{sec:estimator_design} presents the proposed localization framework. Section~\ref{sec:analysis} discusses position identifiability and computational complexity. Numerical results are
presented in Section~\ref{sec:numerical_results}, and Section~\ref{sec:conclusion} concludes
the paper.

\textit{Notation:}
Bold lowercase and uppercase letters denote vectors and matrices, respectively. The superscripts $(\cdot)^\top$, $(\cdot)^{\mathsf{H}}$, and $(\cdot)^\dagger$ denote transpose, Hermitian transpose, and Moore--Penrose pseudoinverse, respectively. The operators $\Re\{\cdot\}$, $\E\{\cdot\}$, $\|\cdot\|$, and $\mathrm{tr}(\cdot)$ denote the real part, expectation, Euclidean norm, and trace, respectively. The operators $\mathrm{diag}(\cdot)$ and $\mathrm{blkdiag}(\cdot)$ construct diagonal and block-diagonal matrices, respectively. The relations $\succeq\mathbf{0}$ and $\succ\mathbf{0}$ denote positive semidefiniteness and positive definiteness, respectively.

\section{System Model}
\label{sec:system_model}

\begin{figure}[!t]
\centering
\includegraphics[width=\columnwidth]{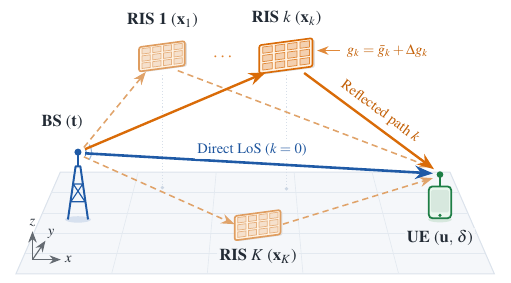}
\caption{Asynchronous single-antenna multi-RIS localization geometry with one direct LoS reference path ($k=0$) and $K$ reflected paths ($k=1,\ldots,K$) under scalar effective-gain uncertainty.}
\label{fig:system_model}
\end{figure}

We consider a single-antenna BS that transmits an orthogonal frequency-division multiplexing (OFDM) pilot to an asynchronous single-antenna user equipment (UE) in the presence of $K$ RIS panels, as illustrated in Fig.~\ref{fig:system_model}. The localization model includes one direct line-of-sight (LoS) path and one dominant effective BS--RIS--UE path per panel. The pilot occupies $N$ subcarriers with spacing $\Delta f$.

\subsection{Geometric Configuration}

The BS and UE positions are $\mathbf t,\mathbf u\in\mathbb R^3$, respectively, and the $k$th RIS is located at $\mathbf x_k\in\mathbb R^3$. The BS and RIS coordinates are known, while the UE position is unknown. Index $k=0$ denotes the direct LoS reference, whereas $k=1,\ldots,K$ indexes the effective reflected paths associated with the corresponding RIS panels. We assume that the direct LoS path is available and that each extracted reflected path is correctly associated with its corresponding RIS.

\subsection{Propagation and Clock Asynchronism}

The noise-free path delays, including a common unknown clock offset $\delta$, are
\begin{align}
\label{eq:tau_k}
\tau_k =
\begin{cases}
\dfrac{\|\mathbf{u}-\mathbf{t}\|}{c} + \delta, & k=0, \\[2ex]
\dfrac{\|\mathbf{x}_k-\mathbf{t}\|}{c} + \dfrac{\|\mathbf{u}-\mathbf{x}_k\|}{c} + \delta, & k=1,\dots,K,
\end{cases}
\end{align}
where $c$ is the speed of light. The localization stage removes $\delta$ by differencing and estimates position without returning a clock estimate.

For transmit power $P_t$ and unit transmit and receive antenna gains, the propagation amplitudes before application of the effective panel gain are~\cite{ellingson2021pathloss}
\begin{align}
\label{eq:alpha_k}
\alpha_k =
\begin{cases}
\dfrac{\lambda\sqrt{P_t}}
{4\pi\|\mathbf u-\mathbf t\|},
& k=0, \\[2ex]
\dfrac{\lambda^2\sqrt{P_t}}
{(4\pi)^2\|\mathbf x_k-\mathbf t\|
\,\|\mathbf u-\mathbf x_k\|},
& k=1,\ldots,K,
\end{cases}
\end{align}
where $\lambda$ is the carrier wavelength. The received amplitude of reflected path $k$ is $A_k=\alpha_k g_k$, where the dimensionless effective amplitude gain $g_k$ represents coherent combining and reflection efficiency under this normalization. For the direct path, $g_0\triangleq1$ and $A_0=\alpha_0$.

\subsection{Received Signal Model}

Let $\varphi_k\in(-\pi,\pi]$ denote the total phase of path $k$. The received sample on subcarrier $n$ is
\begin{equation}
\label{eq:r_n}
r_n = \sum_{k=0}^{K} \alpha_k g_k e^{j\varphi_k} e^{-j2\pi n\Delta f \tau_k} s_n + \omega_n,
\end{equation}
where $n \in \{-(N-1)/2, \dots, (N-1)/2\}$ (assuming $N$ is odd), $s_n$ is the known transmitted pilot symbol with normalized power ($|s_n|^2 = 1$), and $\omega_n \sim \mathcal{CN}(0, \sigma^2)$ is independent circularly symmetric complex Gaussian observation noise. When $M$ statistically independent pilot OFDM symbols are used, \eqref{eq:r_n} applies to every symbol with an additional symbol index.

\subsection{RIS Hardware Imperfections}
\label{subsec:hardware_imperfections}

Each retained path has an effective phase, and each reflected path has a calibrated but uncertain amplitude gain.

\subsubsection{Path-Phase Parameterization}
We parameterize each effective complex coefficient by its amplitude and total phase. Define the physical path lengths $\ell_0=\|\mathbf u-\mathbf t\|$ and $\ell_k=\|\mathbf x_k-\mathbf t\|+\|\mathbf u-\mathbf x_k\|$ for $k>0$. The carrier phase can then be written as
\begin{equation}
\varphi_k=\operatorname{wrap}_{(-\pi,\pi]}\!\left(-\frac{2\pi\ell_k}{\lambda}+\vartheta_k+\vartheta_{\rm c}\right),
\label{eq:geometric_carrier_phase}
\end{equation}
where $\operatorname{wrap}_{(-\pi,\pi]}$ maps an angle to $(-\pi,\pi]$, $\vartheta_k$ is the effective panel phase for $k>0$, $\vartheta_0=0$, and $\vartheta_{\rm c}$ is a common phase offset. The factor $e^{j\varphi_k}$ contains the carrier-frequency phase, while $e^{-j2\pi n\Delta f\tau_k}$ describes phase variation across subcarriers. We treat each total phase as an independent deterministic nuisance parameter in both estimation and HCRB derivation, without exploiting its dependence on position.

\subsubsection{Effective Amplitude-Gain Uncertainty}
We represent the panel response by a real, positive effective path-amplitude gain $g_k$. It can include coherent array gain and is not restricted to the magnitude of an individual passive reflection coefficient. The calibrated gain summarizes the configured panel response without requiring an estimate of every element coefficient.

The scalar prior is a local approximation at a fixed steering state, with position-independent nominal gain and variance. It does not model an angle-dependent beam pattern or element-level defects. The receiver is assumed to know a nominal effective gain $\bar g_k>0$ from calibration or a hardware model, while the actual gain obeys the local stochastic model
\begin{equation}
\label{eq:gain_uncertainty}
g_k=\bar g_k+\Delta g_k,\qquad k=1,\ldots,K,
\end{equation}
where $\Delta g_k$ has zero mean and variance $\sigma_{g,k}^2$. We use the Gaussian approximation $\Delta g_k\sim\mathcal N(0,\sigma_{g,k}^2)$ for first- and second-order analysis and assume $\sigma_{g,k}\ll\bar g_k$, so that the probability of a nonphysical negative gain is negligible. The reflected gain perturbations are modeled as independent with covariance
\begin{equation}
\mathbf Q_g=\mathrm{diag}(\sigma_{g,1}^2,\ldots,\sigma_{g,K}^2).
\end{equation}

\section{Hybrid Position Information}
\label{sec:fundamental_limits}

The position, clock offset, transmit-power scale, and path phases are treated as deterministic unknowns, whereas the effective RIS gains are random nuisance parameters with known prior statistics. Accordingly, we derive the HCRB for position estimation.

\subsection{Parameter Vectors}

We first differentiate the waveform likelihood in channel coordinates, then transform the resulting Fisher information matrix (FIM) to physical coordinates. Define the intermediate channel vector
\begin{align}
\label{eq:psi_def}
\boldsymbol{\psi} \triangleq
\begin{bmatrix}
\boldsymbol{\tau}^\top &
\boldsymbol{\alpha}^\top &
\mathbf g^\top &
\boldsymbol{\varphi}^\top
\end{bmatrix}^\top,
\end{align}
where $\boldsymbol\tau=[\tau_0,\ldots,\tau_K]^\top$, $\boldsymbol\alpha=[\alpha_0,\ldots,\alpha_K]^\top$, $\mathbf g=[g_1,\ldots,g_K]^\top$, and $\boldsymbol\varphi=[\varphi_0,\ldots,\varphi_K]^\top$, so $\boldsymbol\psi\in\mathbb R^{4K+3}$. The physical parameter vector is
\begin{align}
\label{eq:eta_def}
\boldsymbol{\eta} \triangleq
\begin{bmatrix}
\mathbf u^\top & \delta & p & \mathbf g^\top & \boldsymbol\varphi^\top
\end{bmatrix}^\top,
\qquad p\triangleq\sqrt{P_t}.
\end{align}
Here $\boldsymbol\eta\in\mathbb R^{2K+6}$ and $p$ is the positive transmit-amplitude scale. In physical coordinates, $\boldsymbol\alpha$ is constrained by $\mathbf u$ and $p$ through \eqref{eq:alpha_k}, so its components are not independent unknowns.

\subsection{Data Fisher Information Matrix}

Conditioned on a realization of $\mathbf g$, the received samples are complex Gaussian. Using the Slepian--Bangs formula, the conditional data FIM is given by
\begin{align}
\label{eq:FIM_data}
\mathbf J_{\boldsymbol\psi}^{\mathrm{d}}(\mathbf g)
=
\frac{2}{\sigma^2}\sum_n
\Re\!\left\{
\left(\frac{\partial\mu_n}{\partial\boldsymbol\psi}\right)^\mathsf H
\left(\frac{\partial\mu_n}{\partial\boldsymbol\psi}\right)
\right\},
\end{align}
where $\mu_n = \sum_{k=0}^{K}\mu_{n,k}$ is the noiseless received signal in \eqref{eq:r_n}, and $\mu_{n,k}$ denotes the contribution of the $k$th path. For $M$ independent identical pilot symbols, \eqref{eq:FIM_data} is multiplied by $M$. We retain all derivative products, including cross-path terms. Appendix~\ref{app:fim_deriv} gives the derivatives and the resolvable-path approximation, while all reported bounds use the full information.

\subsection{Hybrid Information Matrix}

For the Gaussian local gain model with positive variances, the prior score contributes
\begin{equation}
\label{eq:prior_info}
\mathbf J_g^{\mathrm{p}}=\mathbf Q_g^{-1}
\end{equation}
within the gain-gain block. The hybrid information matrix (HIM) in the channel domain is
\begin{equation}
\label{eq:BIM_psi}
\mathbf J_{\boldsymbol\psi}^{\mathrm{h}}
=
\mathbb E_{\mathbf g}\!\left\{\mathbf J_{\boldsymbol\psi}^{\mathrm{d}}(\mathbf g)\right\}
+\mathbf J_{\boldsymbol\psi}^{\mathrm{p}},
\end{equation}
where $\mathbf J_{\boldsymbol\psi}^{\mathrm{p}}$ is zero except for the $\mathbf g$ block. Taking the expectation in \eqref{eq:BIM_psi} is essential because terms containing $g_k^2$ use $\mathbb E\{g_k^2\}=\bar g_k^2+\sigma_{g,k}^2$, whereas cross-products of independent gains use $\mathbb E\{g_k g_\ell\}=\bar g_k\bar g_\ell$ for $k\ne\ell$. Evaluating the data FIM at $\mathbf g=\bar{\mathbf g}$ instead neglects variance-dependent terms and therefore does not match the definition of the HCRB.

To map this information to physical coordinates, define the Jacobian
\begin{equation}
\boldsymbol\Psi\triangleq\frac{\partial\boldsymbol\psi}{\partial\boldsymbol\eta^\top}.
\end{equation}
The physical-domain HIM is
\begin{equation}
\label{eq:BIM_eta}
\mathbf J_{\boldsymbol\eta}^{\mathrm{h}}
=
\boldsymbol\Psi^\top\mathbf J_{\boldsymbol\psi}^{\mathrm{h}}\boldsymbol\Psi,
\end{equation}
where the Jacobian is independent of the realized gains in the adopted model. Its block structure, detailed in Appendix~\ref{app:fim_deriv}, is
\begin{equation}
\label{eq:Jacobian_Block}
\boldsymbol\Psi=
\begin{pmatrix}
\nabla_{\mathbf u\tau} & \mathbf 1_{K+1} & \mathbf 0 & \mathbf 0 & \mathbf 0 \\
\nabla_{\mathbf u\alpha} & \mathbf 0 & \nabla_{p\alpha} & \mathbf 0 & \mathbf 0 \\
\mathbf 0 & \mathbf 0 & \mathbf 0 & \mathbf I_K & \mathbf 0 \\
\mathbf 0 & \mathbf 0 & \mathbf 0 & \mathbf 0 & \mathbf I_{K+1}
\end{pmatrix}.
\end{equation}

Let $\boldsymbol\xi_d=[\mathbf u^\top,\delta,p,\boldsymbol\varphi^\top]^\top$ collect the deterministic unknowns and $\mathbf r$ stack the received pilot samples. The HCRB follows from the joint density $p(\mathbf r,\mathbf g;\boldsymbol\xi_d)=p(\mathbf r|\mathbf g;\boldsymbol\xi_d)p(\mathbf g)$~\cite{reuven1997hybrid,bay2008hybrid}. Assume parameter-independent support, differentiability, permissible interchange of integration and differentiation, zero-mean score, and nonsingularity of $\mathbf J_{\boldsymbol\eta}^{\mathrm{h}}$ on the identifiable subspace. For hybrid-unbiased estimators in the sense of these references,
\begin{equation}
\mathbb E_{\mathbf r,\mathbf g}\!\left\{(\hat{\boldsymbol\eta}-\boldsymbol\eta)(\hat{\boldsymbol\eta}-\boldsymbol\eta)^\top\right\}
\succeq
(\mathbf J_{\boldsymbol\eta}^{\mathrm{h}})^{-1},
\label{eq:hcrb_inequality}
\end{equation}
where the expectation is over the observations and the random gains.

\subsection{Equivalent Position Information and Position Error Bound}

Partition $\boldsymbol\eta=[\mathbf u^\top,\boldsymbol\nu^\top]^\top$, where $\boldsymbol\nu$ collects all nuisance parameters, and write
\begin{equation}
\mathbf J_{\boldsymbol\eta}^{\mathrm{h}}=
\begin{bmatrix}
\mathbf J_{uu} & \mathbf J_{u\nu}\\
\mathbf J_{\nu u} & \mathbf J_{\nu\nu}
\end{bmatrix}.
\end{equation}
If $\mathbf J_{\nu\nu}\succ\mathbf 0$, the equivalent Fisher information matrix for position is the Schur complement~\cite{shen2010fundamental,boyd2004convex}
\begin{equation}
\label{eq:position_efim}
\mathbf J_u^{\rm e}
=
\mathbf J_{uu}
-\mathbf J_{u\nu}\mathbf J_{\nu\nu}^{-1}\mathbf J_{\nu u}.
\end{equation}
Gains with zero variance are treated as known and excluded from the HIM. For $\mathbf J_{\nu\nu}\succ\mathbf 0$ and $\mathbf J_u^{\mathrm e}\succ\mathbf 0$, the hybrid position error bound (PEB) is
\begin{equation}
\label{eq:PEB}
\mathrm{PEB}=\sqrt{\mathrm{tr}\!\left[
(\mathbf J_u^{\mathrm e})^{-1}\right]}.
\end{equation}
If $\mathbf J_u^{\mathrm e}$ is rank deficient, a finite three-dimensional PEB cannot be obtained from its pseudoinverse~\cite{li2012singular}.

\section{Covariance-Aware Joint Estimation}
\label{sec:estimator_design}

In this section, we develop a covariance-aware WLS estimator that combines TDoA and RSS measurements while accounting for channel extraction errors and RIS gain uncertainty. We also investigate the exactness of semidefinite relaxation for the fixed-weight WLS problem.

\subsection{Pseudo-Linear Measurement Formulation}

The localization stage takes as inputs the extracted path delays $\hat\tau_k$, composite amplitudes $\hat A_k$, and phases $\hat\varphi_k$. The noiseless amplitudes are $A_0=\alpha_0$ and $A_k=\alpha_k g_k$ for $k\ge1$. Let $n_{r,k}$ denote the range-difference extraction error in meters. Differencing the reflected and direct delays removes the common clock offset, giving
\begin{equation}
\begin{aligned}
\hat r_k
&\triangleq c(\hat\tau_k-\hat\tau_0)\\
&=\|\mathbf u-\mathbf x_k\|
+\|\mathbf x_k-\mathbf t\|
-\|\mathbf u-\mathbf t\|+n_{r,k}.
\end{aligned}
\label{eq:rk_def}
\end{equation}
Subtracting the known BS--RIS distance gives
\[
\tilde r_k
\triangleq\hat r_k-\|\mathbf x_k-\mathbf t\|
=\|\mathbf u-\mathbf x_k\|-\|\mathbf u-\mathbf t\|+n_{r,k}.
\]

The amplitudes provide a complementary distance relation. Under \eqref{eq:alpha_k},
\begin{equation}
\frac{A_k}{A_0}
=
\frac{\lambda g_k}{4\pi\|\mathbf x_k-\mathbf t\|}
\frac{\|\mathbf u-\mathbf t\|}{\|\mathbf u-\mathbf x_k\|}.
\end{equation}
The ratio cancels the common transmit-amplitude scale $\sqrt{P_t}$. Using the calibrated nominal gain $\bar g_k$, the receiver forms
\begin{equation}
\hat\rho_k
\triangleq
\left(\frac{4\pi\|\mathbf x_k-\mathbf t\|}{\lambda\bar g_k}\right)^2
\left(\frac{\hat A_k}{\hat A_0}\right)^2.
\label{eq:rho_k_measured}
\end{equation}
With exact calibration and noiseless extraction, this equals the squared distance ratio
\[
\rho_k(\mathbf u)
=
\frac{\|\mathbf u-\mathbf t\|^2}{\|\mathbf u-\mathbf x_k\|^2}.
\]
Residual gain uncertainty perturbs this relation even when extraction noise vanishes. The weighting must therefore account for calibration uncertainty as well as the accuracy of the extracted channel parameters.

\subsection{Stacked Algebraic Model}

Introduce the augmented state
\begin{equation}
\begin{aligned}
\boldsymbol\theta
&\triangleq[\mathbf u^\top,s,q]^\top,\\
s&\triangleq\|\mathbf u-\mathbf t\|,
\qquad q\triangleq\|\mathbf u\|^2.
\end{aligned}
\label{eq:theta-def}
\end{equation}
Squaring the distance relations produces the interleaved system derived in Appendix~\ref{app:wls_deriv},
\begin{equation}
\mathbf h-\boldsymbol\Gamma\boldsymbol\theta
=\boldsymbol\epsilon,
\label{eq:algebraic_system}
\end{equation}
where $\mathbf h\in\mathbb R^{2K}$ and $\boldsymbol\Gamma\in\mathbb R^{2K\times5}$ stack the timing and RSS rows in the order $(r_1,\rho_1,\ldots,r_K,\rho_K)$. Both depend on the measured quantities, so measurement errors perturb the right-hand side and the coefficients of the algebraic equations. The covariance used for weighting must describe their combined effect on $\boldsymbol\epsilon$. Physical consistency additionally requires $s=\|\mathbf u-\mathbf t\|$ and $q=\|\mathbf u\|^2$. Squaring the range-difference equations removes the sign information in $s+\tilde r_k$, and the estimator does not explicitly enforce $s+\tilde r_k\geq0$.

\subsection{Covariance Propagation and WLS Weights}

Two error contributions enter the residuals. Extraction errors perturb the estimated delays and composite amplitudes, while calibration errors perturb the nominal-gain normalization in \eqref{eq:rho_k_measured}. Keeping these contributions separate avoids counting the same gain perturbation twice.

Let
\[
\mathbf n=[n_{r,1},n_{\rho,1},\ldots,n_{r,K},n_{\rho,K}]^\top
\]
collect the first-order extraction errors, where $n_{\rho,k}$ is the dimensionless error in the normalized power ratio. With $\Delta\mathbf g=[\Delta g_1,\ldots,\Delta g_K]^\top$, expansion at nominal gains and fixed geometry gives
\begin{equation}
\boldsymbol\epsilon
\approx\mathbf C_n\mathbf n+\mathbf C_g\Delta\mathbf g,
\label{eq:epsilon_expansion}
\end{equation}
where $\mathbf C_n$ and $\mathbf C_g$ are derived in Appendix~\ref{app:wls_weight_deriv}. Define
\begin{equation}
\begin{aligned}
\mathbf Q_n(\mathbf g)&=\mathrm{Cov}(\mathbf n|\mathbf g),\\
\overline{\mathbf Q}_n&=\E_{\mathbf g}\{\mathbf Q_n(\mathbf g)\}.
\end{aligned}
\label{eq:channel_covariance_average}
\end{equation}
Under conditional centering, $\E\{\mathbf n|\mathbf g\}=\mathbf0$, the extraction--gain cross-covariance vanishes. The first-order residual covariance is therefore
\begin{equation}
\mathbf R_\epsilon
\approx
\mathbf C_n\overline{\mathbf Q}_n\mathbf C_n^\top
+\mathbf C_g\mathbf Q_g\mathbf C_g^\top.
\label{eq:cov_epsilon_robust}
\end{equation}
The derivation is provided in Appendix~\ref{app:wls_weight_deriv}.

The extraction contribution retains the full covariance of the derived measurements, including correlations from joint channel extraction and the shared direct reference. The second contribution accounts for the uncertainty of the calibrated gains. Increasing gain uncertainty raises the modeled uncertainty of the affected RSS residuals and reduces their influence through the covariance weighting.

For positive-definite $\mathbf R_\epsilon$, the weight matrix is
\begin{equation}
\mathbf W=\mathbf R_\epsilon^{-1}.
\label{eq:W_robust}
\end{equation}
Regularization is applied when computing the weights from nearly singular covariance matrices.

\subsection{Iteratively Reweighted WLS Estimator}

The receiver uses the estimated delays, amplitudes, and phases, together with the known noise variance, BS and RIS coordinates, gain-calibration statistics, and search box. It constructs the full reduced-channel data information at $(\hat{\boldsymbol\tau},\hat{\mathbf A},\hat{\boldsymbol\varphi})$ and obtains $\hat{\mathbf Q}_\xi$ by the regularized inversion described in Appendix~\ref{app:wls_weight_deriv}, where
\[
\boldsymbol\xi
=[\boldsymbol\tau^\top,\mathbf A^\top,\boldsymbol\varphi^\top]^\top.
\]

At position iterate $\mathbf u_i$, we evaluate the nominal geometric ratio $\rho_k(\mathbf u_i)$ and define $\tilde A_k=\max\{\hat A_k,\varepsilon_A\}$, where $\varepsilon_A>0$ is a small numerical safeguard. The nonzero entries of the propagation matrix $\mathbf H_i$ are
\begin{align}
(\mathbf H_i)_{2k-1,\tau_0}&=-c,
&(\mathbf H_i)_{2k-1,\tau_k}&=c,\nonumber\\
(\mathbf H_i)_{2k,A_0}&=-\frac{2\rho_k(\mathbf u_i)}{\tilde A_0},
&(\mathbf H_i)_{2k,A_k}&=\frac{2\rho_k(\mathbf u_i)}{\tilde A_k}.
\label{eq:geometry_assisted_jacobian}
\end{align}
Column subscripts identify components of $\boldsymbol\xi$, and all phase columns are zero. The implemented extraction-covariance approximation is
\begin{equation}
\widehat{\overline{\mathbf Q}}_n^{(i)}
=\mathbf H_i\hat{\mathbf Q}_\xi\mathbf H_i^\top.
\label{eq:geometry_assisted_covariance}
\end{equation}
It uses geometric ratio numerators and observed amplitude denominators. A literal differential at the observed channel would use $\hat\rho_k$ in the numerators, so \eqref{eq:geometry_assisted_covariance} is a geometry-assisted approximation to the averaged extraction contribution. With the residual Jacobians evaluated at $\mathbf u_i$, the covariance becomes
\begin{equation}
\begin{aligned}
\hat{\mathbf R}_\epsilon^{(i)}
&=
\mathbf C_n^{(i)}
\widehat{\overline{\mathbf Q}}_n^{(i)}
(\mathbf C_n^{(i)})^\top\\
&\quad+
\mathbf C_g^{(i)}\mathbf Q_g(\mathbf C_g^{(i)})^\top.
\end{aligned}
\label{eq:implemented_residual_covariance}
\end{equation}
The corresponding weight matrix $\mathbf W_i$ is obtained by regularized inversion of $\hat{\mathbf R}_\epsilon^{(i)}$. We enforce geometric consistency by substituting
\[
\boldsymbol\theta(\mathbf u)
=
[\mathbf u^\top,\|\mathbf u-\mathbf t\|,\|\mathbf u\|^2]^\top.
\]
Each inner solve then refines only the three position coordinates, with its weights held fixed, by minimizing
\begin{equation}
\begin{aligned}
f_i(\mathbf u)
&=\|\mathbf L_i[\mathbf h-\boldsymbol\Gamma\boldsymbol\theta(\mathbf u)]\|^2,\\
\mathbf L_i^\top\mathbf L_i&=\mathbf W_i.
\end{aligned}
\label{eq:local_objective}
\end{equation}

The initial position is obtained from a row-normalized singular value decomposition of the algebraic system. Each fixed-weight problem is solved using a damped Levenberg--Marquardt (LM) algorithm, with steps projected onto the search box and accepted only if the objective does not increase. A multistart strategy is employed in the first solve. The residual covariance and corresponding weights are updated at the current position estimate in each outer iteration and held fixed during the inner solve. The resulting algorithm is local and does not guarantee global optimality. Numerical solver settings are provided in Appendix~\ref{app:wls_weight_deriv}-D.

\subsection{Semidefinite Relaxation and Fixed-Weight Recovery}

For theoretical analysis, hold $\mathbf W\succ\mathbf0$ fixed. The physically constrained WLS problem is
\begin{equation}
\min_{\boldsymbol\theta}
(\mathbf h-\boldsymbol\Gamma\boldsymbol\theta)^\top
\mathbf W
(\mathbf h-\boldsymbol\Gamma\boldsymbol\theta)
\end{equation}
subject to the two physical consistency equalities
\begin{align}
\boldsymbol\theta^\top\mathbf B_1\boldsymbol\theta
+2\mathbf b_1^\top\boldsymbol\theta&=0,
\label{eq:QCQP_c1}\\
\boldsymbol\theta^\top\mathbf B_2\boldsymbol\theta
+2\mathbf b_2^\top\boldsymbol\theta+c_2&=0,
\label{eq:QCQP_c2}
\end{align}
and the physical inequalities $s=\theta_4\ge0$, $q=\theta_5\ge0$, and search-box bounds $\ell_j\le\theta_j\le b_j$ for $j=1,2,3$. Here $\ell_j$ and $b_j$ are the lower and upper coordinate bounds, respectively, and the quadratic-constraint matrices and coefficients are given in Appendix~\ref{app:wls_deriv}. Although $q\ge0$ is redundant for a physical state, it is included explicitly in the numerical formulation.

The resulting quadratically constrained quadratic program (QCQP) is nonconvex. Introduce $\boldsymbol\Theta=\boldsymbol\theta\boldsymbol\theta^\top$ and relax the rank-one constraint through the Schur-complement positive-semidefinite (PSD) condition. The convex SDR is the semidefinite program (SDP)
\begin{subequations}
\label{eq:SDR_problem}
\begin{align}
\min_{\boldsymbol\theta,\boldsymbol\Theta}\quad&
\mathrm{tr}\!\left(
\boldsymbol\Omega
\begin{bmatrix}
\boldsymbol\Theta&\boldsymbol\theta\\
\boldsymbol\theta^\top&1
\end{bmatrix}\right)
\label{eq:SDR_obj}\\
\mathrm{s.t.}\quad&
\Theta_{1,1}+\Theta_{2,2}+\Theta_{3,3}-\theta_5=0,
\label{eq:sdr_c1}\\
&\Theta_{4,4}-\theta_5
+2\mathbf t^\top\boldsymbol\theta_{1:3}
=\|\mathbf t\|^2,
\label{eq:sdr_c2}\\
&\theta_4\ge0,
\label{eq:sdr_spositive}\\
&\theta_5\ge0,\quad
\ell_j\le\theta_j\le b_j,\quad j=1,2,3,
\label{eq:sdr_box}\\
&\Theta_{j,j}\le(\ell_j+b_j)\theta_j-\ell_jb_j,
\quad j=1,2,3,
\label{eq:sdr_moments}\\
&
\begin{bmatrix}
\boldsymbol\Theta&\boldsymbol\theta\\
\boldsymbol\theta^\top&1
\end{bmatrix}\succeq\mathbf0,
\label{eq:sdr_psd}
\end{align}
\end{subequations}
where
\begin{equation}
\boldsymbol\Omega=
\begin{bmatrix}
\boldsymbol\Gamma^\top\mathbf W\boldsymbol\Gamma
&-\boldsymbol\Gamma^\top\mathbf W\mathbf h\\
-\mathbf h^\top\mathbf W\boldsymbol\Gamma
&\mathbf h^\top\mathbf W\mathbf h
\end{bmatrix}.
\end{equation}
The diagonal moment bounds follow from $(\theta_j-\ell_j)(b_j-\theta_j)\ge0$ for every feasible physical state. Thus, every boxed QCQP point lifts to a feasible SDP matrix with the same objective, and the exact SDP optimum is a lower bound on the fixed-weight QCQP optimum~\cite{luo2010sdr}. If an exact SDP optimizer has rank one, it recovers a globally optimal QCQP state, including for noisy observations. This conditional statement does not guarantee that a noisy optimizer will have rank one. The PSD constraint implies, by the Schur complement,
\begin{equation}
\boldsymbol\Theta-\boldsymbol\theta\boldsymbol\theta^\top
\succeq\mathbf0.
\end{equation}

\begin{theorem}[Small-noise exactness for fixed weights]
\label{thm:sdr_small_noise}
Let $\mathbf h_0=\boldsymbol\Gamma_0\boldsymbol\theta(\mathbf u_0)$,
$\mathrm{rank}(\boldsymbol\Gamma_0)=5$, and
$\mathbf W_0\succ0$ hold for a calibrated noiseless instance.
Let $\mathbf u_0$ lie strictly inside the search box, with $s_0,q_0>0$.
For sufficiently small perturbations of
$(\boldsymbol\Gamma_0,\mathbf h_0,\mathbf W_0)$
with $\mathbf W\succ0$, \eqref{eq:SDR_problem} has a unique
rank-one lifted optimizer that recovers a global minimizer
of the boxed~QCQP.
\end{theorem}

\begin{IEEEproof}[Proof]
\IEEEQEDoff
The nominal objective has Hessian
$2\boldsymbol\Gamma_0^\top\mathbf W_0\boldsymbol\Gamma_0\succ0$
and unique unconstrained minimizer
$\boldsymbol\theta(\mathbf u_0)$ with zero cost.
The equality gradients
$(2\mathbf u_0^\top,0,-1)$ and
$(2\mathbf t^\top,2s_0,-1)$
are independent, so the equality variety is smooth and satisfies the constraint qualification. The objective-perturbation stability theorem in \cite[Th.~3.9]{cifuentes2022stability} therefore gives exact rank-one recovery for the equality-only SDP in a neighborhood of this instance. Its recovered state remains inside the box with positive $s,q$ by continuity. Its rank-one lift consequently satisfies all added inequalities, including the diagonal moment bounds. Restricting the equality-only SDP by these valid constraints preserves its unique optimizer and optimum.
\end{IEEEproof}

The theorem guarantees global recovery of the fixed-weight QCQP solution via SDR under sufficiently small perturbations of a calibrated noiseless instance. It neither specifies an admissible noise radius nor guarantees convergence or global optimality of the iterative WLS algorithm used in the simulations.

\subsection{Reference Estimators}

We compare algebraic WLS with hardware-unaware fusion, TDoA-only WLS, and RSS-only WLS. All methods use the same channel-extraction outputs and the same observed-channel covariance construction described above, followed by their respective measurement equations and weights.

The \emph{hardware-unaware fusion} baseline treats the calibrated gains as exact. It uses the same hybrid algebraic equations and local solver but omits the gain-error contribution, setting
\begin{equation}
\mathbf W_{\rm HU}
=
\left(\mathbf C_n\overline{\mathbf Q}_n\mathbf C_n^\top\right)^{-1}.
\label{eq:W_unaware}
\end{equation}
Its implementation uses the corresponding estimated extraction covariance and the same regularization procedure. This comparison isolates the effect of including gain uncertainty in the weights.

The \emph{TDoA-only} baseline retains the range-difference equations. Let $\mathbf S_r\in\mathbb R^{K\times2K}$ select the odd interleaved rows and define
\[
\begin{aligned}
\mathbf h_r&=\mathbf S_r\mathbf h,
&\boldsymbol\Gamma_r&=\mathbf S_r\boldsymbol\Gamma,\\
\mathbf R_r&=\mathbf S_r\mathbf R_\epsilon\mathbf S_r^\top,
&\mathbf W_r&=\mathbf R_r^{-1}.
\end{aligned}
\]
The baseline minimizes the same physical WLS objective using $(\mathbf h_r,\boldsymbol\Gamma_r,\mathbf W_r)$, with timing-only initialization and refinement. Classical hyperbolic localization provides the underlying geometric formulation~\cite{chan1994hyperbolic}. In the implemented receiver, the timing covariance is obtained from the observed-channel covariance and can depend on estimated amplitudes. Thus, the term \emph{TDoA-only} specifies the position constraints used by the estimator rather than imposing amplitude-independent covariance weights.

The \emph{RSS-only} baseline uses the standalone ratio equations
\begin{equation}
\begin{aligned}
(1-\hat\rho_k)q
&+2(\hat\rho_k\mathbf x_k-\mathbf t)^\top\mathbf u\\
&=\hat\rho_k\|\mathbf x_k\|^2-\|\mathbf t\|^2.
\end{aligned}
\label{eq:rss_only_algebraic_constraint}
\end{equation}
Its initialization, residual covariance, and local refinement use these equations without measured range differences. Because the RSS rows of the hybrid system also contain $\tilde r_k$, the RSS-only baseline uses separate ratio identities rather than selecting those rows.

\section{Identifiability and Computational Complexity}
\label{sec:analysis}
In this section, we examine position identifiability and analyze the computational complexity of the proposed localization method.

\subsection{Identifiability}

Unique recovery of the unconstrained augmented state $\boldsymbol\theta\in\mathbb R^5$ requires $\mathrm{rank}(\boldsymbol\Gamma)=5$, and hence $K\ge3$. The physically constrained problem, however, has only three independent position coordinates.

Under nominal gain calibration, let $d_k=\|\mathbf u-\mathbf x_k\|$, $\mathbf e_0=(\mathbf u-\mathbf t)/s$, and $\mathbf e_k=(\mathbf u-\mathbf x_k)/d_k$. The position gradients of the noiseless measurements $r_k^o=d_k-s$ and $\rho_k^o=s^2/d_k^2$ are
\begin{align}
\nabla_{\mathbf u}r_k^o
&=\mathbf e_k-\mathbf e_0,\nonumber\\
\nabla_{\mathbf u}\rho_k^o
&=2\rho_k^o\left(
\frac{\mathbf e_0}{s}-\frac{\mathbf e_k}{d_k}
\right).
\label{eq:physical_measurement_gradients}
\end{align}
Let $\mathbf G_u\in\mathbb R^{2K\times3}$ stack the transposes of these gradients. The condition $\mathrm{rank}(\mathbf G_u)=3$ ensures local position identifiability and can hold even with two RISs. Global uniqueness further depends on the deployment geometry and the admissible position region. For the hybrid information model, position identifiability is characterized by $\mathbf J_u^{\mathrm e}\succ\mathbf 0$ in Section~\ref{sec:fundamental_limits}.

\subsection{Computational Complexity}

The complexity analysis begins with the extracted channel parameters and includes the receiver's covariance calculation and position refinement. The channel information has dimension $3(K+1)$, while the joint algebraic residual has dimension $2K$. Closed-form centered-tone kernels evaluate the pairwise channel-information entries in $\mathcal O(K^2)$ operations. Dense covariance propagation, spectral regularization, and factorization require $\mathcal O(K^3)$ operations. Once the whitened algebraic matrix and measurement vector are formed, each three-variable LM step costs $\mathcal O(K)$, including residual and Jacobian evaluation. With a fixed number of initial starts, at most $I_{\rm LM}$ inner iterations per solve, and $I_{\rm rw}$ outer solves, the dominant cost is
\begin{equation}
\mathcal O\!\left(
I_{\rm rw}\left[K^3+I_{\rm LM}K\right]
\right).
\label{eq:localization_complexity}
\end{equation}
The storage requirement is $\mathcal O(K^2)$ for the dense covariance matrices.

The separate fixed-weight SDR in \eqref{eq:SDR_problem} has a $6\times6$ PSD block and a fixed number of constraints, independent of $K$. Additional panels change the objective coefficients through the measurement system and its weights without enlarging the lifted optimization variable. Standard semidefinite optimization methods therefore operate on a fixed-size problem once these coefficients have been formed~\cite{boyd2004convex,luo2010sdr}. The SDR solve and any subsequent recovery are additional to covariance and coefficient formation, while preliminary waveform-level path extraction has a separate search and optimization cost outside this analysis.

\section{Numerical Results}
\label{sec:numerical_results}

\subsection{Simulation Setup}

We consider an asymmetric three-RIS deployment with two panels on one side of the BS--UE line and the third on the opposite side. Path phases are generated from the propagation path lengths.

Table~\ref{tab:simulation_setup} lists the nominal simulation parameters. Unless otherwise specified, the reference SNR is 20~dB, the bandwidth is 20~MHz, and the relative RIS-gain standard deviation is 5\%. When one parameter is varied, all remaining parameters retain their nominal values unless stated otherwise in the corresponding subsection.

\begin{table}[!t]
\caption{Nominal Simulation Parameters}
\label{tab:simulation_setup}
\centering
\small
\begin{tabular}{lc}
\hline
Quantity & Nominal value \\
\hline
Carrier frequency, $f_c$ & 3~GHz \\
Number of subcarriers, $N$ & 1023 \\
Number of pilot symbols, $M$ & 30 \\
Number of RIS panels, $K$ & 3 \\
Elements per RIS, $N_s$ & 256 \\
Nominal effective RIS gain, $\bar g_k$ & 256 \\
Bandwidth & 20~MHz \\
Reference LoS SNR, $A_0^2/\sigma^2$ & 20~dB \\
Relative RIS-gain standard deviation & 5\% \\
Monte Carlo trials, $L$ & $10^5$ \\
\hline
\end{tabular}
\end{table}

The paired Monte Carlo trials use a post-extraction Gaussian model with correlated delay, amplitude, and phase estimation errors and independent RIS-gain perturbations. The generating covariance is evaluated at nominal gains, and the simulations do not perform waveform-level path extraction. Appendix~\ref{app:wls_weight_deriv} specifies the generation and receiver procedures. Position accuracy is measured by the root-mean-square error (RMSE),
\begin{equation}
\mathrm{RMSE}
=
\sqrt{\frac{1}{L}\sum_{\ell=1}^{L}
\left\|\hat{\mathbf u}^{(\ell)}-\mathbf u\right\|^2},
\label{eq:simulation_rmse}
\end{equation}
where $\hat{\mathbf u}^{(\ell)}$ is the estimated UE position in trial $\ell$, $\mathbf u$ is the true position, and $L$ is the number of trials. All returned estimates, including iteration-limited solutions, contribute to the reported RMSE. The waveform-based PEB in \eqref{eq:PEB} is reported in meters as a theoretical reference.

\subsection{Effect of SNR}

\begin{figure}[!t]
\centering
\includegraphics[width=\columnwidth]{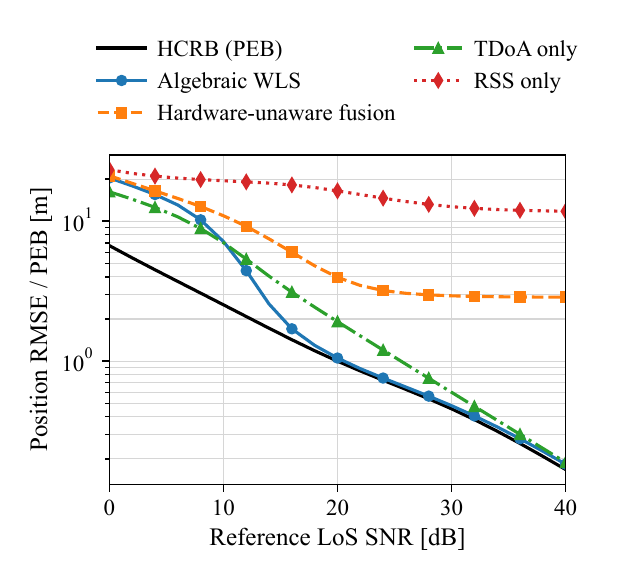}
\caption{Position RMSE and hybrid PEB versus reference LoS SNR (2-dB steps) under the nominal parameters in Table~\ref{tab:simulation_setup}.}
\label{fig:position_rmse_and_peb_vs_snr}
\end{figure}

Fig.~\ref{fig:position_rmse_and_peb_vs_snr} shows a transition in the benefit of joint timing and amplitude processing as the reference SNR increases. At low SNRs, algebraic WLS performs worse than TDoA-only WLS, with 0-dB RMSEs of 20.39 and 16.24~m, respectively. The amplitude ratios are affected by substantial extraction noise as well as RIS-gain uncertainty in this regime. The observed degradation is consistent with unreliable amplitude ratios perturbing the nonlinear fusion problem, showing that accounting for their uncertainty in the weights does not guarantee an improvement over timing-only estimation.

The crossover occurs between 10 and 12~dB, and algebraic WLS achieves a lower RMSE at every sampled point from 12~dB onward. Its RMSE decreases more sharply through this transition, consistent with the amplitude ratios becoming sufficiently reliable to contribute useful distance information despite residual gain uncertainty. At 20~dB, algebraic WLS achieves $1.052$~m RMSE, compared with $1.916$~m for TDoA-only WLS, a reduction of $45.1$\%. It also approaches the waveform-based hybrid PEB, lying $5.3$\% above the $0.9993$-m reference value.

At higher SNRs, the additional benefit of amplitude information diminishes as timing accuracy improves. At 40~dB, the RMSEs are 0.1835~m for algebraic WLS and 0.1892~m for TDoA-only WLS. Thus, the fusion advantage in this deployment is largest at intermediate SNRs, where amplitude measurements provide useful information alongside the less accurate timing measurements.

Solver diagnostics help delimit these results. At the nominal operating point, no observation guards or final boundary hits occur, and although $96.42$\% of trials reach the outer-solve limit without satisfying the outer displacement tolerance, all final inner solves satisfy their stopping criteria. At $0$~dB, amplitude flooring affects $21.32$\% of trials and $31.85$\% of final inner solves fail to satisfy their stopping criteria. Because the reported RMSE includes these trials, it characterizes the implemented finite-budget procedure rather than a converged outer iteration.

\subsection{Effect of RIS-Gain Uncertainty}

\begin{figure}[!t]
\centering
\includegraphics[width=\columnwidth]{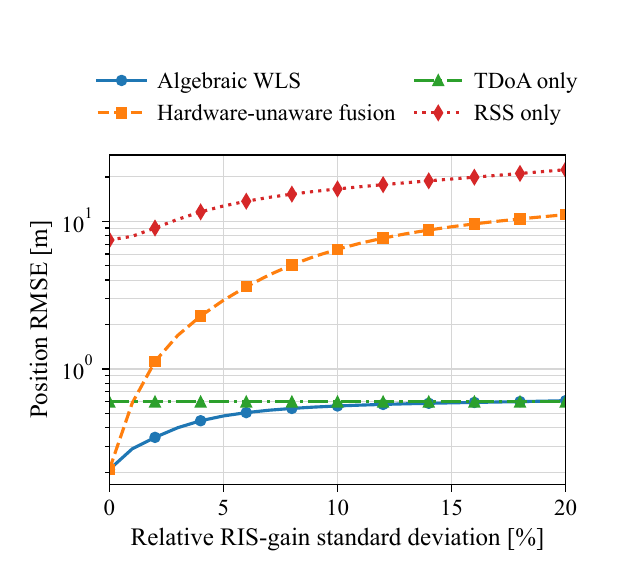}
\caption{Position RMSE versus relative RIS-gain standard deviation (1\% steps) at 30~dB reference LoS SNR, with all other parameters as in Table~\ref{tab:simulation_setup}.}
\label{fig:position_rmse_vs_ris_gain_uncertainty}
\end{figure}

Fig.~\ref{fig:position_rmse_vs_ris_gain_uncertainty} shows that the benefit of amplitude information depends on the accuracy of RIS-gain calibration. At low gain uncertainty, the amplitude ratios provide reliable distance information and algebraic WLS improves on TDoA-only WLS. With known gains, their RMSEs are 0.2086 and 0.5986~m, respectively. Hardware-unaware fusion coincides with algebraic WLS at this point because the gain-error covariance vanishes, giving both methods the same observations and weights.

As gain uncertainty increases, the amplitude-to-distance relationship becomes less reliable. Hardware-unaware fusion omits the gain-error contribution from its weights and continues to give excessive influence to the affected amplitude constraints. Its RMSE consequently increases substantially. Algebraic WLS includes this contribution in the residual covariance, reducing the influence of unreliable amplitude constraints and giving timing information a greater relative role. Its RMSE approaches the TDoA-only value as the amplitude constraints become less informative. At 20\% relative gain standard deviation, algebraic WLS achieves an RMSE of 0.6102~m, compared with 0.5986~m for TDoA-only WLS and 11.094~m for hardware-unaware fusion. The weighting therefore limits degradation in this experiment, although fusion is slightly worse than timing alone at the highest tested uncertainty.

The nearly flat TDoA-only curve reflects the simulation's error-generation convention. Gain perturbations modify the reflected amplitudes, while the generating timing covariance and paired timing-error draws remain fixed across the sweep.

\subsection{Effect of Bandwidth}

\begin{figure}[!t]
\centering
\includegraphics[width=\columnwidth]{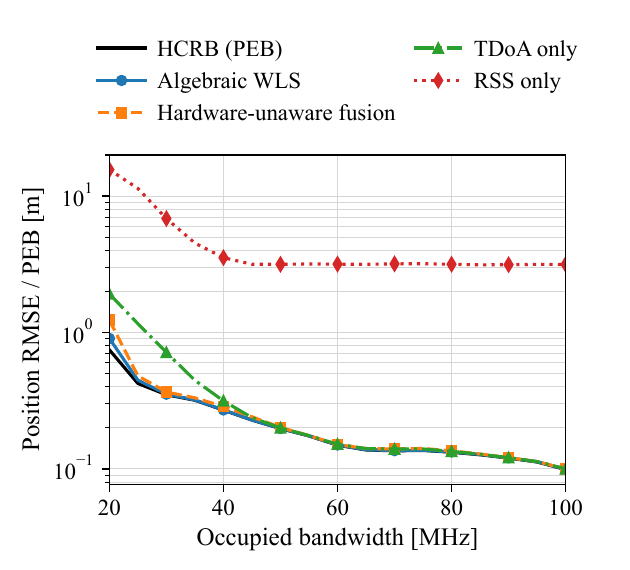}
\caption{Position RMSE and hybrid PEB versus occupied bandwidth (5-MHz steps) at 1\% relative RIS-gain standard deviation, with all other parameters as in Table~\ref{tab:simulation_setup}.}
\label{fig:position_rmse_and_peb_vs_bandwidth}
\end{figure}

Fig.~\ref{fig:position_rmse_and_peb_vs_bandwidth} shows that amplitude information provides a substantial localization benefit at limited bandwidth. A smaller bandwidth reduces delay sensitivity and makes paths with closely spaced delays harder to distinguish. Their frequency-domain signatures overlap more strongly, coupling the estimation errors of the path parameters and reducing the accuracy of the resulting TDoA measurements. In the evaluated geometry, the maximum correlation between path signatures falls from $0.571$ at $20$~MHz to $0.081$ at $100$~MHz. The covariance model retains cross-path terms throughout the sweep.

Under the relatively accurate gain calibration used here, amplitude ratios supply useful distance information when timing measurements are less accurate. At $20$~MHz, algebraic WLS achieves an RMSE of $0.9050$~m, compared with $1.9185$~m for TDoA-only WLS, a reduction of $52.8$\%. Hardware-unaware fusion also benefits from the reliable amplitude information and improves on TDoA-only WLS, although its RMSE of $1.2311$~m remains above that of algebraic WLS. Accounting for the remaining gain uncertainty therefore still improves the fusion weights even when the calibration error is small.

As bandwidth increases, timing becomes more accurate and the additional benefit of RSS diminishes. The algebraic WLS, hardware-unaware fusion, and TDoA-only curves approach one another and the waveform-based hybrid PEB. At 100~MHz, both inner and outer stopping criteria are satisfied, and algebraic WLS and TDoA-only WLS achieve RMSEs of $0.09949$ and $0.10021$~m, respectively, compared with a PEB of $0.09903$~m. RSS-only RMSE also decreases over the lower portion of the bandwidth range but levels off near $3.16$~m. Its bandwidth dependence arises through the accuracy of the jointly extracted amplitudes and their coupling to other channel parameters, since bandwidth does not enter the RSS-ratio geometry directly.

\subsection{Spatial Variation of the PEB}

\begin{figure}[!t]
\centering
\includegraphics[width=\columnwidth]{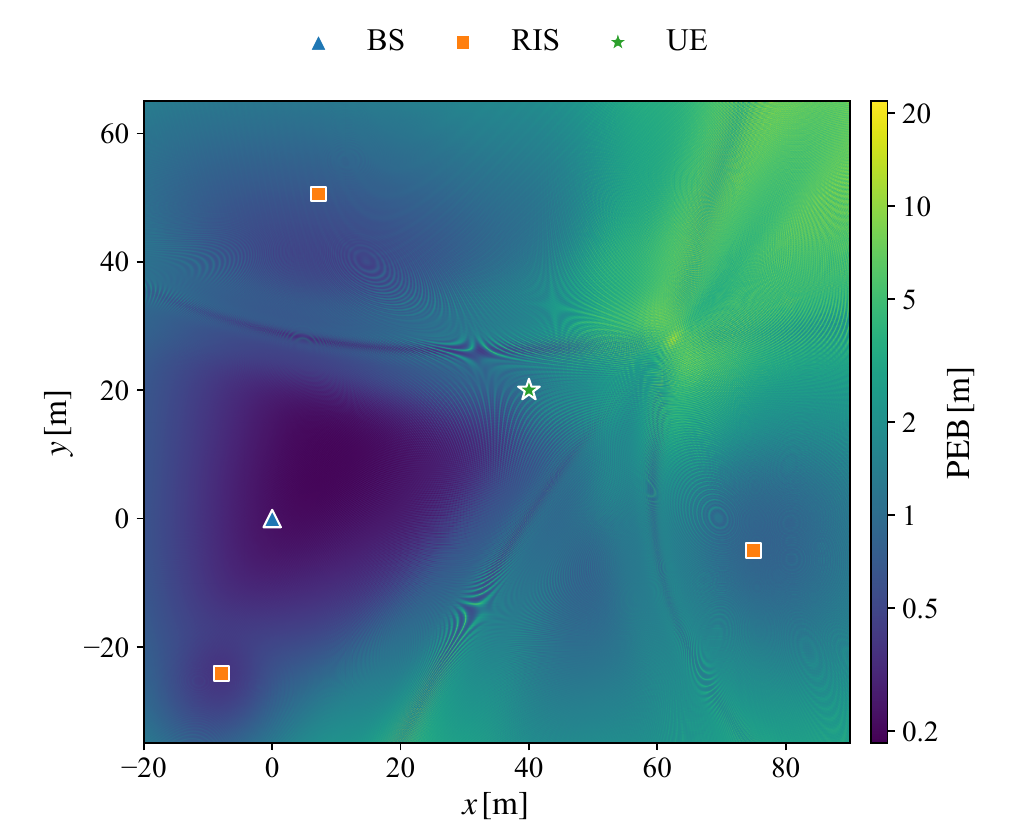}
\caption{Spatial hybrid PEB at UE height $z=1.5$~m ($1401\times1401$ grid) under the nominal parameters in Table~\ref{tab:simulation_setup}, with fixed receiver-noise variance ($20$~dB LoS SNR at the nominal UE position) and path-length carrier phases.}
\label{fig:spatial_position_error_bound}
\end{figure}

Fig.~\ref{fig:spatial_position_error_bound} shows the spatial distribution of the hybrid PEB over a horizontal UE plane. The map exhibits relatively low PEB near the BS and localized regions of low PEB near the RIS sites. This pattern is consistent with the distance-dependent amplitudes in the propagation model. Proximity to the BS strengthens the direct reference path, while proximity to an RIS strengthens its reflected path through the shorter RIS--UE segment. With receiver-noise variance held fixed, these stronger observations can provide more position information.

\section{Conclusion}
\label{sec:conclusion}

We developed a covariance-aware algebraic WLS estimator for asynchronous multi-RIS localization using reference-path TDoA and normalized RSS ratios to remove the common clock offset and transmit-power scale. Its first-order residual covariance accounts for cross-path extraction correlations and residual RIS-gain uncertainty, complemented by a waveform-based HCRB and a small-perturbation exactness result for a fixed-weight SDR.
In  simulations of a three-RIS deployment ($20$~MHz, $20$~dB reference SNR, and $5$\% relative gain standard deviation), algebraic WLS reduces position RMSE by $45.1$\% relative to TDoA-only WLS and $73.5$\% relative to hardware-unaware fusion. Fusion helps most at limited bandwidth, intermediate SNR, and accurate gain calibration, but can degrade accuracy at low SNR or high gain uncertainty.
\appendices

\section{Waveform Information and Physical Jacobian}
\label{app:fim_deriv}

With $\mu_{n,k}$ denoting the $k$th path summand in \eqref{eq:r_n}, the waveform derivatives are
\begin{align}
\frac{\partial\mu_n}{\partial\tau_k}&=-j2\pi n\Delta f\,\mu_{n,k},\label{eq:deriv_tau}\\
\frac{\partial\mu_n}{\partial\alpha_k}&=\mu_{n,k}/\alpha_k,\label{eq:deriv_alpha}\\
\frac{\partial\mu_n}{\partial g_k}&=\mu_{n,k}/g_k,\quad k\ge1,\label{eq:deriv_g}\\
\frac{\partial\mu_n}{\partial\varphi_k}&=j\mu_{n,k}.\label{eq:deriv_varphi}
\end{align}
The delay, propagation-amplitude, and phase derivatives apply for $k=0,\ldots,K$, while $g_0=1$ is fixed. Substitution into \eqref{eq:FIM_data} gives the complete data FIM.

For unit-modulus pilots, define the finite-bandwidth kernels
\begin{equation}
\mathcal D_m(\Delta\tau)=\sum_n n^m e^{-j2\pi n\Delta f\Delta\tau},\quad m=0,1,2.
\end{equation}
Cross-path entries contain these kernels multiplied by path amplitudes and $e^{j(\varphi_\ell-\varphi_k)}$. Their smallness must be assessed with the order-specific normalizations $N$, $\sqrt{N\sum_n n^2}$, and $\sum_n n^2$. For centered tones, $\sum_n n=0$ cannot serve as a first-order normalization.

The same-path entries for one pilot symbol are
\begin{align}
[J_{\tau\tau}]_{k,k}&=\frac{2A_k^2}{\sigma^2}\sum_n(2\pi n\Delta f)^2,\\
[J_{\varphi\varphi}]_{k,k}&=2NA_k^2/\sigma^2,\\
[J_{\alpha\alpha}]_{k,k}&=2Ng_k^2/\sigma^2,\quad g_0=1,\\
[J_{gg}^{\mathrm d}]_{k,k}&=2N\alpha_k^2/\sigma^2,\quad k\ge1,\\
[J_{\alpha g}]_{k,k}&=2N\alpha_k g_k/\sigma^2,\quad k\ge1.
\end{align}
For centered tones, the same-path delay/amplitude, delay/gain, amplitude/phase, gain/phase, and delay/phase terms vanish. This orthogonality does not extend to different paths. Dropping the cross-path blocks gives only a resolvable-path approximation. Independent repeated symbols multiply the information by $M$.

For the physical transformation, let $d_0=\|\mathbf u-\mathbf t\|$, $d_{u,k}=\|\mathbf u-\mathbf x_k\|$, and $d_{t,k}=\|\mathbf x_k-\mathbf t\|$. Differentiating \eqref{eq:tau_k} and \eqref{eq:alpha_k} gives
\begin{align}
\frac{\partial\tau_0}{\partial\mathbf u^\top}&=\frac{(\mathbf u-\mathbf t)^\top}{cd_0},&
\frac{\partial\tau_k}{\partial\mathbf u^\top}&=\frac{(\mathbf u-\mathbf x_k)^\top}{cd_{u,k}},\nonumber\\
\frac{\partial\alpha_0}{\partial\mathbf u^\top}&=-\frac{\alpha_0(\mathbf u-\mathbf t)^\top}{d_0^2},&
\frac{\partial\alpha_k}{\partial\mathbf u^\top}&=-\frac{\alpha_k(\mathbf u-\mathbf x_k)^\top}{d_{u,k}^2}.
\end{align}
These rows form $\nabla_{\mathbf u\tau}$ and $\nabla_{\mathbf u\alpha}$ in \eqref{eq:Jacobian_Block}. The remaining nonzero blocks are $\partial\boldsymbol\tau/\partial\delta=\mathbf1_{K+1}$, $\partial\boldsymbol\alpha/\partial p=\boldsymbol\alpha/p$, and the identity mappings for gains and phases. Delays do not depend on $p$, and amplitudes have no explicit dependence on $\delta$, $\mathbf g$, or $\boldsymbol\varphi$. All other blocks are zero. Thus \eqref{eq:Jacobian_Block} supplies the full physical Jacobian without imposing path orthogonality.

\section{Algebraic Measurement Identities}
\label{app:wls_deriv}

For the state in \eqref{eq:theta-def}, the noiseless geometric difference $r_k^o=\|\mathbf u-\mathbf x_k\|-s$ satisfies
\begin{align}
\|\mathbf u-\mathbf x_k\|^2&=(s+r_k^o)^2,\label{eq:square_r_step1}\\
s^2&=q+\|\mathbf t\|^2-2\mathbf t^\top\mathbf u.\label{eq:s2_expansion}
\end{align}
Subtracting the direct-distance identity from \eqref{eq:square_r_step1}, then replacing $r_k^o$ by $\tilde r_k$, gives the range row
\begin{equation}
\begin{aligned}
h_{r,k}&=\|\mathbf x_k\|^2-\|\mathbf t\|^2-\tilde r_k^2,\\
\boldsymbol\gamma_{r,k}^\top&=[2(\mathbf x_k-\mathbf t)^\top,\,2\tilde r_k,\,0].
\end{aligned}\label{eq:r-row}
\end{equation}
The noiseless ratio satisfies $s^2=\rho_k^o(s+r_k^o)^2$, or
\begin{equation}
(1-\rho_k^o)s^2-2\rho_k^o r_k^o s-\rho_k^o(r_k^o)^2=0.
\end{equation}
Substituting \eqref{eq:s2_expansion} and using the measured ratio gives
\begin{equation}
\begin{aligned}
h_{\rho,k}&=\hat\rho_k\tilde r_k^2-(1-\hat\rho_k)\|\mathbf t\|^2,\\
\boldsymbol\gamma_{\rho,k}^\top&=[-2(1-\hat\rho_k)\mathbf t^\top,\,-2\hat\rho_k\tilde r_k,\,1-\hat\rho_k].
\end{aligned}\label{eq:gamma-row}
\end{equation}
For each row, $\epsilon_{r,k}=h_{r,k}-\boldsymbol\gamma_{r,k}^\top\boldsymbol\theta$ and $\epsilon_{\rho,k}=h_{\rho,k}-\boldsymbol\gamma_{\rho,k}^\top\boldsymbol\theta$. Stacking in the order $(r_1,\rho_1,\ldots,r_K,\rho_K)$ gives \eqref{eq:algebraic_system}, and all residual and covariance matrices use this interleaving.

Physical consistency requires
\begin{align}
\mathbf u^\top\mathbf u-q&=0,\label{eq:app_cons1}\\
s^2-q-\|\mathbf t\|^2+2\mathbf t^\top\mathbf u&=0.\label{eq:app_cons2}
\end{align}
Equivalently,
\begin{align}
\boldsymbol\theta^\top\mathbf B_1\boldsymbol\theta+2\mathbf b_1^\top\boldsymbol\theta&=0,\label{eq:app_B1b1}\\
\boldsymbol\theta^\top\mathbf B_2\boldsymbol\theta+2\mathbf b_2^\top\boldsymbol\theta+c_2&=0,\label{eq:app_B2b2c2}
\end{align}
where
\begin{align}
\mathbf B_1&=\mathrm{diag}(1,1,1,0,0),&\mathbf b_1&=-\tfrac12\mathbf e_5,\nonumber\\
\mathbf B_2&=\mathrm{diag}(0,0,0,1,0),&\mathbf b_2&=[\mathbf t^\top,0,-\tfrac12]^\top,
\end{align}
$\mathbf e_5$ is the fifth coordinate vector, and $c_2=-\|\mathbf t\|^2$. These coefficients give \eqref{eq:QCQP_c1}--\eqref{eq:QCQP_c2}, while $s\ge0$ selects the physical direct distance.

\section{Residual Covariance Propagation}
\label{app:wls_weight_deriv}

This appendix derives the covariance used to weight the algebraic TDoA--RSS residuals. We distinguish extraction errors in the composite channel parameters from uncertainty in the calibrated RIS gains, then describe the receiver approximation and simulation conventions.

\subsection{First-Order Residuals}

At the true UE position $\mathbf u^o$, define
\[
\begin{aligned}
s^o&=\|\mathbf u^o-\mathbf t\|, &
d_k^o&=\|\mathbf u^o-\mathbf x_k\|,\\
r_k^o&=d_k^o-s^o, &
\rho_k^o&=(s^o/d_k^o)^2.
\end{aligned}
\]
For an expansion about the nominal gains, write
\begin{align}
\tilde r_k&=r_k^o+n_{r,k},
\label{eq:app_noise_r}\\
\hat\rho_k&\approx\rho_k^o+n_{\rho,k}+n_{g,k},
\label{eq:app_noise_rho}
\end{align}
where $n_{r,k}$ and $n_{\rho,k}$ denote first-order extraction errors, while $n_{g,k}$ denotes the contribution of nominal-gain error. With noiseless extraction, \eqref{eq:rho_k_measured} gives
\[
\hat\rho_k=\rho_k^o\left(\frac{g_k}{\bar g_k}\right)^2.
\]
Hence, for $g_k=\bar g_k+\Delta g_k$,
\begin{equation}
n_{g,k}\approx\zeta_k\Delta g_k,
\qquad
\zeta_k=\frac{2\rho_k^o}{\bar g_k}.
\label{eq:n_gk_deriv}
\end{equation}

Evaluating the rows in Appendix~\ref{app:wls_deriv} at the true physical state gives the exact residual identities
\begin{align}
\epsilon_{r,k}
&=(d_k^o)^2-(s^o+\tilde r_k)^2,
\label{eq:app_exact_range_residual}\\
\epsilon_{\rho,k}
&=\hat\rho_k(s^o+\tilde r_k)^2-(s^o)^2.
\label{eq:app_exact_ratio_residual}
\end{align}
Using $\rho_k^o(d_k^o)^2=(s^o)^2$ and retaining only first-order terms yields
\begin{align}
\epsilon_{r,k}
&\approx-2d_k^o n_{r,k},
\label{eq:app_epsilon_r}\\
\epsilon_{\rho,k}
&\approx2\rho_k^o d_k^o n_{r,k}
 +(d_k^o)^2n_{\rho,k}\nonumber\\
&\quad +(d_k^o)^2\zeta_k\Delta g_k.
\label{eq:app_epsilon_rho}
\end{align}
The corresponding perturbation matrices are
\begin{equation}
\begin{aligned}
\mathbf C_{n,k}
&=
\begin{bmatrix}
-2d_k^o&0\\
2\rho_k^o d_k^o&(d_k^o)^2
\end{bmatrix},\\
\mathbf c_{g,k}
&=
\begin{bmatrix}
0\\
(d_k^o)^2\zeta_k
\end{bmatrix}.
\end{aligned}
\label{eq:app_residual_jacobians}
\end{equation}
Assembling these blocks diagonally gives $\mathbf C_n\in\mathbb R^{2K\times2K}$ and $\mathbf C_g\in\mathbb R^{2K\times K}$ in \eqref{eq:epsilon_expansion}, using the interleaved order $(r_1,\rho_1,\ldots,r_K,\rho_K)$.

The expansion neglects quadratic gain terms as well as higher-order extraction terms. In particular, before observation guards and without extraction noise,
\begin{equation}
\E_{\mathbf g}\{\hat\rho_k\}
=
\rho_k^o\left(1+\frac{\sigma_{g,k}^2}{\bar g_k^2}\right).
\label{eq:app_ratio_mean_shift}
\end{equation}
Thus, the first-order gain model omits a mean shift equal to 4\% of $\rho_k^o$ at 20\% relative gain standard deviation. This is a property of the unguarded ratio transformation, rather than an exact bias prediction for the simulated estimator.

\subsection{Composite-Channel Covariance}

Recall the composite channel vector $\boldsymbol\xi=[\boldsymbol\tau^\top,\mathbf A^\top,\boldsymbol\varphi^\top]^\top$, where $A_0=\alpha_0$ and $A_k=\alpha_k g_k$ for $k\ge1$. The amplitudes therefore already contain the realized gains. Conditional on $\mathbf g$, let $\mathbf Q_\xi(\mathbf g)$ denote the extraction-error covariance. For the smooth measurement mapping
\[
\mathbf z(\boldsymbol\xi)
=
[\tilde r_1,\rho_1,\ldots,\tilde r_K,\rho_K]^\top,
\]
define $\mathbf H(\mathbf g)=\partial\mathbf z/\partial\boldsymbol\xi^\top$, evaluated at the corresponding noiseless channel. Its nonzero entries are
\begin{align}
\frac{\partial\tilde r_k}{\partial\tau_0}&=-c,
&
\frac{\partial\tilde r_k}{\partial\tau_k}&=c,
\nonumber\\
\frac{\partial\rho_k}{\partial A_0}
&=-\frac{2\rho_k}{A_0},
&
\frac{\partial\rho_k}{\partial A_k}
&=\frac{2\rho_k}{A_k}.
\label{eq:app_measurement_jacobian}
\end{align}
All phase derivatives are zero. Phase uncertainty nevertheless affects the delay--amplitude covariance through inversion of the full channel information matrix.

First-order propagation gives
\begin{equation}
\mathbf Q_n(\mathbf g)
\approx
\mathbf H(\mathbf g)\mathbf Q_\xi(\mathbf g)
\mathbf H(\mathbf g)^\top.
\label{eq:app_conditional_measurement_covariance}
\end{equation}
Let $\mathbf J_\xi^{\mathrm d}$ denote the data FIM with respect to the composite channel parameters $\boldsymbol\xi$, obtained from \eqref{eq:FIM_data} by differentiating the received signal with respect to $\boldsymbol\xi$. For a locally identifiable channel, an efficient-extraction approximation is $\mathbf Q_\xi(\mathbf g)\approx(\mathbf J_\xi^{\mathrm d})^{-1}$, yielding
\begin{equation}
\mathbf Q_n(\mathbf g)
\approx
\mathbf H(\mathbf g)(\mathbf J_\xi^{\mathrm d})^{-1}
\mathbf H(\mathbf g)^\top.
\label{eq:Qn_composite}
\end{equation}
The full covariance retains correlations from joint extraction and from the common direct-path reference. No separate gain derivative is included in this conditional extraction mapping because the nominal-gain error is represented by $\mathbf C_g\Delta\mathbf g$ in \eqref{eq:epsilon_expansion}.

Assume that the linearized extraction errors are conditionally centered, $\E\{\mathbf n|\mathbf g\}=\mathbf0$. Then
\begin{equation}
\E\{\mathbf n\Delta\mathbf g^\top\}
=
\E_{\mathbf g}\!\left\{
\E\{\mathbf n|\mathbf g\}\Delta\mathbf g^\top
\right\}
=\mathbf0.
\label{eq:app_extraction_gain_cross_covariance}
\end{equation}
Consequently, with fixed nominal residual Jacobians, the law of total covariance gives
\begin{equation}
\begin{aligned}
\mathbf R_\epsilon
&\approx
\mathbf C_n\overline{\mathbf Q}_n\mathbf C_n^\top
+\mathbf C_g\mathbf Q_g\mathbf C_g^\top,\\
\overline{\mathbf Q}_n
&=\E_{\mathbf g}\{\mathbf Q_n(\mathbf g)\},
\end{aligned}
\label{eq:app_total_residual_covariance}
\end{equation}
which recovers \eqref{eq:cov_epsilon_robust}. Independence between extraction error and gain uncertainty is not required. Replacing $\overline{\mathbf Q}_n$ by $\mathbf Q_n(\bar{\mathbf g})$ is an additional nominal-covariance approximation, and conditional bias would require extra covariance and cross-covariance terms.

\subsection{Receiver Approximation and Numerical Sampling}

The receiver uses the geometry-assisted propagation in \eqref{eq:geometry_assisted_jacobian}--\eqref{eq:implemented_residual_covariance}, whereas the generating covariance used in the simulations is evaluated at nominal gains and is distinct from this observation-dependent approximation.

Both generating and receiver channel covariances use scaled spectral regularization. For a composite-amplitude vector $\mathbf a=[a_0,\ldots,a_K]^\top$, define
\[
\mathbf D_\xi(\mathbf a)
=
\mathrm{diag}\!\left(
10^{-7}\mathbf1_{K+1},
\tilde{\mathbf a},
\mathbf1_{K+1}
\right),
\]
where $\tilde a_k=\max\{a_k,\varepsilon_A\}$, with $\varepsilon_A=10^{-15}$ used throughout the numerical implementation. For the eigendecomposition
\[
\mathbf D_\xi\mathbf J_\xi^{\mathrm{d}}\mathbf D_\xi
=
\mathbf V\mathrm{diag}(\lambda_j)\mathbf V^\top,
\]
where $\mathbf V$ contains orthonormal eigenvectors and $\lambda_j$ are the eigenvalues, the regularized covariance is
\begin{equation}
\begin{aligned}
\mathbf Q_{\xi,\mathrm{reg}}
&=
\mathbf D_\xi\mathbf V
\mathrm{diag}\!\left(\frac{1}{\max\{\lambda_j,\eta_{\rm reg}\}}\right)
\mathbf V^\top\mathbf D_\xi,\\
\eta_{\rm reg}&=\max\{10^{-10}\lambda_{\max},10^{-12}\}.
\end{aligned}
\label{eq:app_regularized_channel_covariance}
\end{equation}
The generator evaluates this expression at nominal amplitudes and geometric path phases to obtain $\mathbf Q_{\xi,\mathrm{gen}}$. The receiver evaluates it at the observed channel parameters to obtain $\hat{\mathbf Q}_\xi$. An active spectral floor changes the inverse-information covariance, and the regularized matrix is the covariance used by the numerical procedure.

At each operating point, the generator draws joint Gaussian extraction errors with covariance $\mathbf Q_{\xi,\mathrm{gen}}$ and independent gain perturbations. The gains modify the reflected amplitudes, while $\mathbf Q_{\xi,\mathrm{gen}}$ remains fixed across gain realizations. Thus, the simulation retains extraction correlations but does not include gain-dependent changes in the generating covariance. The receiver covariance and iterative WLS weights remain observation dependent.

The generator floors gains at $0.05\bar g_k$ and extracted amplitudes at $0.02A_k^{\mathrm{nom}}$, and clips the derived ratios to $[10^{-4},10^4]$. A numerical floor of $10^{-8}$ m is applied to distances in the residual covariance computation. For residual whitening, the residual covariance is scaled by its standard deviations, and the eigenvalues of the resulting correlation matrix are floored at $\max\{10^{-10}\lambda_{\max},10^{-12}\}$, where $\lambda_{\max}$ is its largest eigenvalue. These safeguards are part of the numerical procedure, while the preceding differential analysis describes the local, unguarded model.

\subsection{Numerical Solver Settings}

The LM steps are limited to $20$~m and projected onto the search box $[-50,80]\times[-50,80]\times[-20,30]$~m. The damping parameter is initialized at $10^{-3}$, divided by three after accepted steps, and multiplied by ten after rejected steps, within $[10^{-12},10^{12}]$. Each inner solve is limited to 30 iterations, with a displacement tolerance of $10^{-5}$~m and a scaled-gradient tolerance of $10^{-7}(1+\sqrt{f_i})$.

The algebraic initialization uses augmented-state column scales $(20,20,20,20,400)$. The initial position is projected onto the search box, with nonfinite components replaced by the corresponding coordinates of the box center. The first fixed-weight solve uses three starting points: the algebraic initializer, the box center, and the anchor centroid with height $1.5$~m. All three starts use the weights computed at the algebraic initializer, and the solution with the lowest objective is selected.

The outer procedure is limited to three solves, with a displacement tolerance of $10^{-4}$~m.

\section*{Acknowledgment}

The authors used OpenAI's ChatGPT to assist with proofreading, language editing, the organization and rewriting of portions of the manuscript, and simulation code review. The authors reviewed and approved the resulting content and take full responsibility for this work.

\bibliographystyle{IEEEtran}
\bibliography{References}

@article{cifuentes2022stability,
  author = {Cifuentes, Diego and Agarwal, Sameer and Parrilo, Pablo A. and Thomas, Rekha R.},
  title = {On the Local Stability of Semidefinite Relaxations},
  journal = {Mathematical Programming},
  volume = {193},
  number = {2},
  pages = {629--663},
  year = {2022},
  doi = {10.1007/s10107-021-01696-1}
}

@article{elzanaty2021ris,
  author = {A. Elzanaty and A. Guerra and F. Guidi and M.-S. Alouini},
  title = {Reconfigurable Intelligent Surfaces for Localization: Position and Orientation Error Bounds},
  journal = {IEEE Transactions on Signal Processing},
  volume = {69},
  pages = {5386--5402},
  year = {2021},
  doi = {10.1109/TSP.2021.3101644}
}

@article{ghaseminajm2022ris,
  author = {Ghaseminajm, Fariba and Alsmadi, Malek and Tubail, Deeb and Ikki, Salama S},
  title = {{RIS}-aided mobile localization error bounds under hardware impairments},
  journal = {IEEE Transactions on Communications},
  volume = {70},
  number = {12},
  pages = {8331--8341},
  year = {2022},
  publisher = {IEEE},
  doi = {10.1109/TCOMM.2022.3220319}
}

@article{ozturk2023amplitude,
  author = {C. Ozturk and M. F. Keskin and H. Wymeersch and S. Gezici},
  title = {{RIS}-Aided Near-Field Localization Under Phase-Dependent Amplitude Variations},
  journal = {IEEE Transactions on Wireless Communications},
  volume = {22},
  number = {8},
  pages = {5550--5566},
  year = {2023},
  doi = {10.1109/TWC.2023.3235306}
}

@article{ozturk2024pixel,
  author = {C. Ozturk and M. F. Keskin and V. Sciancalepore and H. Wymeersch and S. Gezici},
  title = {{RIS}-Aided Localization Under Pixel Failures},
  journal = {IEEE Transactions on Wireless Communications},
  volume = {23},
  number = {8},
  pages = {8314--8329},
  year = {2024},
  doi = {10.1109/TWC.2023.3348421}
}

@article{bayraktar2024joint,
  author = {M. Bayraktar and N. Gonz{\'a}lez-Prelcic and G. C. Alexandropoulos and H. Chen},
  title = {{RIS}-Aided Joint Channel Estimation and Localization at {mmWave} Under Hardware Impairments: A Dictionary Learning-Based Approach},
  journal = {IEEE Transactions on Wireless Communications},
  volume = {23},
  number = {12},
  pages = {19696--19712},
  year = {2024},
  doi = {10.1109/TWC.2024.3486007}
}

@article{yan2025ris,
  author = {H. Yan and H. Chen and W. Liu and S. Yang and G. Wang and C. Yuen},
  title = {{RIS}-Enabled Joint Near-Field {3D} Localization and Synchronization in {SISO} Multipath Environments},
  journal = {IEEE Transactions on Green Communications and Networking},
  volume = {9},
  number = {1},
  pages = {367--379},
  year = {2025},
  doi = {10.1109/TGCN.2024.3422992}
}

@article{sun2026near,
  author = {Sun, Bo and Keskin, Musa Furkan and Pourafzal, Alireza and Chen, Hui and Rahal, Moustafa and Talvitie, Jukka and Wymeersch, Henk and Valkama, Mikko},
  title = {Near-Field {RIS}-Aided Localization Under Deliberate Model Misspecification: Bounds and Algorithms},
  journal = {IEEE Transactions on Wireless Communications},
  volume = {25},
  pages = {13945--13961},
  year = {2026},
  publisher = {IEEE},
  doi = {10.1109/TWC.2026.3672291}
}

@article{coluccia2019hybrid,
  author = {Coluccia, Angelo and Fascista, Alessio},
  title = {Hybrid {TOA}/{RSS} range-based localization with self-calibration in asynchronous wireless networks},
  journal = {Journal of Sensor and Actuator Networks},
  volume = {8},
  number = {2},
  year = {2019},
  publisher = {MDPI},
  note = {Art. no. 31},
  doi = {10.3390/jsan8020031}
}

@article{katwe2020nlos,
  author = {Katwe, Mayur and Ghare, Pradnya and Sharma, Prabhat Kumar and Kothari, Ashwin},
  title = {{NLOS} error mitigation in hybrid {RSS}-{TOA}-based localization through semi-definite relaxation},
  journal = {IEEE Communications Letters},
  volume = {24},
  number = {12},
  pages = {2761--2765},
  year = {2020},
  publisher = {IEEE},
  doi = {10.1109/LCOMM.2020.3020948}
}

@article{rahal2023performance,
  author = {Rahal, Moustafa and Denis, Beno{\^\i}t and Keykhosravi, Kamran and Keskin, Musa Furkan and Uguen, Bernard and Alexandropoulos, George C and Wymeersch, Henk},
  title = {Performance of {RIS}-aided near-field localization under beams approximation from real hardware characterization},
  journal = {EURASIP Journal on Wireless Communications and Networking},
  volume = {2023},
  number = {1},
  year = {2023},
  publisher = {Springer},
  note = {Art. no. 86},
  doi = {10.1186/s13638-023-02294-9}
}

@article{wymeersch2020radio,
  author = {H. Wymeersch and J. He and B. Denis and A. Clemente and M. Juntti},
  title = {Radio Localization and Mapping With Reconfigurable Intelligent Surfaces: Challenges, Opportunities, and Research Directions},
  journal = {IEEE Vehicular Technology Magazine},
  volume = {15},
  number = {4},
  pages = {52--61},
  year = {2020},
  doi = {10.1109/MVT.2020.3023682}
}

@article{ma2023survey,
  author = {T. Ma and Y. Xiao and X. Lei and L. Zhang and Y. Niu and G. K. Karagiannidis},
  title = {Reconfigurable Intelligent Surface-Assisted Localization: Technologies, Challenges, and the Road Ahead},
  journal = {IEEE Open Journal of the Communications Society},
  volume = {4},
  pages = {1430--1451},
  year = {2023},
  doi = {10.1109/OJCOMS.2023.3292052}
}

@article{emenonye2024farfield,
  author = {D.-R. Emenonye and H. S. Dhillon and R. M. Buehrer},
  title = {Fundamentals of {RIS}-Aided Localization in the Far-Field},
  journal = {IEEE Transactions on Wireless Communications},
  volume = {23},
  number = {4},
  pages = {3408--3424},
  year = {2024},
  doi = {10.1109/TWC.2023.3307818}
}

@inproceedings{keykhosravi2021siso,
  author = {K. Keykhosravi and M. F. Keskin and G. Seco-Granados and H. Wymeersch},
  title = {{SISO} {RIS}-Enabled Joint {3D} Downlink Localization and Synchronization},
  booktitle = {ICC 2021 - IEEE International Conference on Communications},
  pages = {1--6},
  year = {2021},
  doi = {10.1109/ICC42927.2021.9500281}
}

@inproceedings{laaraiedh2011sdp,
  author = {M. Laaraiedh and S. Avrillon and N. Amiot and B. Uguen},
  title = {A Semidefinite Programming Approach to Hybrid Localization Using {RSSI} and {TOA}},
  booktitle = {2011 8th Workshop on Positioning, Navigation and Communication},
  pages = {106--110},
  year = {2011},
  doi = {10.1109/WPNC.2011.5961024}
}

@article{shen2010fundamental,
  author = {Shen, Yuan and Win, Moe Z},
  title = {Fundamental limits of wideband localization---{Part I}: A general framework},
  journal = {IEEE Transactions on Information Theory},
  volume = {56},
  number = {10},
  pages = {4956--4980},
  year = {2010},
  publisher = {IEEE},
  doi = {10.1109/TIT.2010.2060110}
}

@article{reuven1997hybrid,
  author = {I. Reuven and H. Messer},
  title = {A {Barankin}-Type Lower Bound on the Estimation Error of a Hybrid Parameter Vector},
  journal = {IEEE Transactions on Information Theory},
  volume = {43},
  number = {3},
  pages = {1084--1093},
  year = {1997},
  doi = {10.1109/18.568725}
}

@article{bay2008hybrid,
  author = {S. Bay and B. Geller and A. Renaux and J.-P. Barbot and J.-M. Brossier},
  title = {On the Hybrid {Cram{\'e}r Rao} Bound and Its Application to Dynamical Phase Estimation},
  journal = {IEEE Signal Processing Letters},
  volume = {15},
  pages = {453--456},
  year = {2008},
  doi = {10.1109/LSP.2008.921461}
}

@article{luo2010sdr,
  author = {Z.-Q. Luo and W.-K. Ma and A. M.-C. So and Y. Ye and S. Zhang},
  title = {Semidefinite Relaxation of Quadratic Optimization Problems},
  journal = {IEEE Signal Processing Magazine},
  volume = {27},
  number = {3},
  pages = {20--34},
  year = {2010},
  doi = {10.1109/MSP.2010.936019}
}

@book{boyd2004convex,
  author = {Boyd, Stephen and Vandenberghe, Lieven},
  title = {Convex Optimization},
  year = {2004},
  publisher = {Cambridge University Press},
  doi = {10.1017/CBO9780511804441}
}

@article{chan1994hyperbolic,
  author = {Y. T. Chan and K. C. Ho},
  title = {A Simple and Efficient Estimator for Hyperbolic Location},
  journal = {IEEE Transactions on Signal Processing},
  volume = {42},
  number = {8},
  pages = {1905--1915},
  year = {1994},
  doi = {10.1109/78.301830}
}

@article{wang2020tdoarssd,
  author = {Z. Wang and H. Zhang and T. Lu and X. Liu and Z. Wei and Gulliver, T. Aaron},
  title = {{TDOA} and {RSSD} Based Hybrid Passive Source Localization with Unknown Transmit Power},
  journal = {IETE Journal of Research},
  volume = {66},
  number = {4},
  pages = {533--545},
  year = {2020},
  doi = {10.1080/03772063.2018.1497551}
}

@article{li2012singular,
  author = {Y.-H. Li and P.-C. Yeh},
  title = {An Interpretation of the {Moore--Penrose} Generalized Inverse of a Singular {Fisher} Information Matrix},
  journal = {IEEE Transactions on Signal Processing},
  volume = {60},
  number = {10},
  pages = {5532--5536},
  year = {2012},
  doi = {10.1109/TSP.2012.2208105}
}

@article{yang2018robust,
  author = {S. Yang and G. Wang and Y. Hu and H. Chen},
  title = {Robust Differential Received Signal Strength Based Localization With Model Parameter Errors},
  journal = {IEEE Signal Processing Letters},
  volume = {25},
  number = {11},
  pages = {1740--1744},
  year = {2018},
  doi = {10.1109/LSP.2018.2872901}
}

@article{wang2025factorgraph,
  author = {M. Wang and M. Jin and Q. Guo},
  title = {Hybrid {RSS}/{TDOA} Target Localization With Unknown Model Parameters: A Factor Graph Approach},
  journal = {IEEE Transactions on Aerospace and Electronic Systems},
  volume = {61},
  number = {6},
  pages = {17758--17771},
  year = {2025},
  doi = {10.1109/TAES.2025.3606449}
}

@inproceedings{ellingson2021pathloss,
  author = {S. W. Ellingson},
  title = {Path Loss in Reconfigurable Intelligent Surface-Enabled Channels},
  booktitle = {2021 IEEE 32nd Annual International Symposium on Personal, Indoor and Mobile Radio Communications (PIMRC)},
  pages = {829--835},
  year = {2021},
  doi = {10.1109/PIMRC50174.2021.9569465}
}
\end{document}